\documentclass{article}
\usepackage{graphicx}
\usepackage{amsfonts}
\usepackage{amsmath}\allowdisplaybreaks
\usepackage{amssymb}
\usepackage{url}

\usepackage{dsfont}
\usepackage{fancyhdr}
\usepackage{indentfirst}
\usepackage{enumerate}
\usepackage[normalem]{ulem}
\usepackage{mathrsfs}
\usepackage{multirow}
\usepackage{diagbox}
\usepackage{tikz}
 \usepackage[colorlinks=true,citecolor=blue]{hyperref}
\usepackage{amsthm}
\usepackage{color}

\usepackage[misc]{ifsym}

\definecolor{DarkGreen}{rgb}{0.2,0.6,0.2}

\definecolor{purple}{rgb}{0.6,0.3,0.8}

\usepackage{natbib}
\usepackage{comment}

\def\d{\mathrm{d}}
\def\laweq{\buildrel \mathrm{d} \over =}

\newcommand{\X}{\mathcal{X}} 
\newcommand{\R}{\mathbb{R}}

\newcommand{\N}{\mathbb{N}}
\newcommand{\p}{\mathbb{P}} 
 
\newcommand{\id}{\mathds{1}}

\renewcommand{\epsilon}{\varepsilon}

\theoremstyle{plain}
\newtheorem{theorem}{Theorem}
\newtheorem{corollary}{Corollary}
\newtheorem{lemma}{Lemma}
\newtheorem{proposition}{Proposition}
\theoremstyle{definition}

\newtheorem{example}{Example}

\theoremstyle{remark}
\newtheorem{remark}{Remark}

\usepackage[onehalfspacing]{setspace}

\newcommand{\VaR}{\mathrm{VaR}}

\usepackage{footmisc}
\title{Pareto Optimality for Distortion Risk Measures\vspace{0.1cm}\\Beyond Risk Aversion}

\author{
Mario Ghossoub\thanks%
  {Department of Statistics and Actuarial Science,
  University of Iowa,
  Iowa City, Iowa, USA.
  E-mail: \href{mailto:mario-ghossoub@uiowa.edu}
  {mario-ghossoub@uiowa.edu}.}
  \and Qinghua Ren\thanks%
  {University of Toronto and York University,
  Toronto, Ontario, Canada.
  E-mail: \href{mailto:qinghua.ren@utoronto.ca}
  {qinghua.ren@utoronto.ca}.}
  \and Ruodu Wang\thanks%
  {Department of Statistics and Actuarial Science,
  University of Waterloo,
  Waterloo, Ontario, Canada.
  E-mail: \href{mailto:wang@uwaterloo.ca}{wang@uwaterloo.ca}.}
  }

\begin{document}
\maketitle
\begin{abstract}
This paper studies Pareto-optimal risk sharing under distortion risk measures beyond universal risk aversion. In a general constrained framework, we identify conditions under which every Pareto-optimal allocation can be supported by weighted-sum optimization, covering both risk-averse and risk-seeking agents. For two agents, we develop an alternative formulation based on constrained optimization. Under homogeneous preferences, we show that convexity of the resulting frontier ensures that imposing equality of individual risk assessments does not increase the infimum of their sum. 
We identify settings in which convexity arises beyond
conventional assumptions on risk preferences, with
explicit characterizations for risk sharing with
Value-at-Risk and for Bernoulli aggregate risks.
We also provide an analytical counterexample showing that convexity may fail even when both agents use the same smooth and strictly increasing distortion function. Our results highlight the interplay between risk preferences, feasibility constraints and the distribution of the aggregate loss in shaping the Pareto frontier.

\end{abstract}

\section{Introduction}

Risk sharing is a central problem in actuarial science, mathematical finance and decision theory. 
A group of agents facing an aggregate loss seeks to divide it into individual positions so that no agent can be made better off without making another agent worse off. 
This leads naturally to the notion of Pareto optimality. 
The set of attainable risk vectors is called the risk possibility set, and its efficient boundary is the Pareto frontier. 
A standard way to obtain Pareto-optimal allocations is to minimize a weighted sum of the agents' individual risk values, where the weights represent the relative importance assigned to the agents in the social objective. 
When all weights are strictly positive, any optimizer of such a weighted-sum problem is Pareto optimal. 
The converse direction is more complicated. 
Since smaller risk values are preferred, the relevant geometric object is the risk possibility set together with all componentwise worse risk vectors. 
If this upper set is convex, supporting-hyperplane arguments imply that the full Pareto frontier can be recovered by varying the weights. 
The main goal of this paper is to investigate whether this convexity property holds in constrained risk sharing problems under distortion risk measures, since this determines whether weighted-sum methods can recover the full constrained Pareto frontier.

Weighted-sum methods are standard tools for studying Pareto optimality. 
This idea underlies much of the classical risk sharing literature, beginning with the expected-utility results of \citet{borch1962} and \citet{wilson1968theory}. 
In insurance design, related Pareto and weighted-objective methods appear in the classical deductible results of \citet{Arrow1963}, \citet{mossin1968aspects}, and \citet{raviv1979design}. 
More recent work studies Pareto efficiency in centralized and decentralized insurance markets, including centralized flood-risk insurance markets, peer-to-peer insurance, and robust distortion-risk-measure models \citep{abdikerimova2022peer, denuit2020investing, feng2023peer, boonen2024pareto, ghossoubzhuchong2024}.

For monetary utilities and convex risk measures, this approach is closely connected to inf-convolution. 
The inf-convolution corresponds to the equal-weight case and computes the smallest aggregate risk value attainable by decomposing the total risk among the agents.  
This approach has been developed in the risk-sharing literature by \citet{gerber1978pareto}, \citet{barrieu2005inf}, \citet{jouini2008optimal}, \citet{filipovic2008optimal}, and \citet{acciaio2007optimal}. 
Further existence and structural results have been obtained for law-invariant monetary utilities, non-monotone monetary functionals, quasi-convex or quasi-concave risk measures, and SSD-preserving utility functionals; see, for instance, \citet{heath2004pareto}, \citet{tsanakas2009split}, \citet{mastrogiacomo2015pareto}, \citet{RavanelliSvindland2014}, \citet{mao2020risk}, \citet{liebrich2024risk}, and \citet{ghossoub2024efficiency}. 
In risk-averse settings, these optimization methods are closely connected to comonotonicity, following the comonotonic improvement theorem of \citet{landsberger1994co} and its extensions by \citet{dana2003modelling}, \citet{ludkovski2008comonotonicity}, \citet{carlier2012pareto}, and \citet{denuitetal2023comonotonicity}.

Weighted-sum and inf-convolution methods also play an important role beyond the convex risk-measure setting. 
For quantile-based and tail-risk measures, Pareto-optimal risk sharing has been studied by \citet{embrechts2018quantile,embrechts2020quantile}, \citet{liu2022inf}, and \citet{weber2018solvency}. 
In contrast to the risk-averse case, optimal allocations in such models may exhibit counter-monotonic or non-comonotonic structures. 
Recent work by \citet{lauzier2023pairwise,lauzier2024negatively} develops a counter-monotonic improvement theorem for risk-seeking agents, while \citet{ghossoub2024counter,ghossoub2024counterb} study counter-monotonic risk sharing under homogeneous and heterogeneous distortion risk measures. 
These results show that beyond universal risk aversion, the geometry of the attainable risk set and the structure of optimal allocations can differ substantially from the classical comonotonic case.

In the unconstrained setting on $L^\infty$, the weighted-sum characterization simplifies further for monetary risk measures. 
As shown by \citet{gerber1978pareto} and developed in \citet{barrieu2005inf}, \citet{jouini2008optimal}, \citet{filipovic2008optimal}, \citet{acciaio2007optimal}, and \citet{embrechts2018quantile}, translation invariance gives a particularly simple Pareto structure. 
Deterministic side payments can be exchanged among agents without changing the aggregate loss, so once the minimum total risk value is attained, this value can be redistributed through constants. 
The Pareto frontier is therefore flat, and Pareto optimality is characterized by the inf-convolution of the agents' risk measures.

The setting of this paper is different in two respects. 
First, we work with distortion risk measures generated by general distortion functions, without imposing concavity or convexity. 
Thus, agents need not be risk averse or risk seeking, and the usual convexity  arguments may not apply. 
Second, we impose feasibility constraints on allocations. 
A typical requirement is that a positive aggregate loss should be shared through nonnegative individual allocations. 
Such a constraint is natural in insurance and reinsurance, where a risk-transfer contract should not generate gains from realized losses or assign more than the total loss to one party. 
Moreover, as shown in \cite{ghossoub2024counterb}, the unconstrained inf-convolution may be unbounded even when the aggregate risk is bounded, which provides an additional motivation for studying constrained allocation problems.
These constraints change the geometry of the Pareto frontier. 
Unlike in the unconstrained setting, deterministic
side payments may violate the feasibility constraints.
The flat-frontier simplification therefore no longer
applies, and the geometry of the constrained risk
possibility set becomes central to the study of
Pareto optimality.

The main contributions of the paper are as follows.
First, we identify conditions under which the weighted-sum
approach recovers all Pareto-optimal allocations in a
constrained setting. Theorem~\ref{thm:averse_seek} covers both risk-averse agents with convex feasibility constraints
and risk-seeking agents with mixture-closed feasibility
constraints and an independent randomization device.
Second, for two agents with nonnegative allocations,
Theorem~\ref{thm:full_chac_pare} provides an equivalent
formulation of Pareto optimality through a one-parameter family of constrained optimization problems under a strict
monotonicity assumption. The resulting value function
provides a direct approach to studying the Pareto frontier
when weighted-sum optimization may fail to recover all efficient allocations. Moreover,
Proposition~\ref{prop:homogeneous-equality} gives an economic interpretation of its convexity. Under homogeneous preferences,
a convex frontier function ensures that imposing equality of individual risk assessments does not increase the infimum of their sum. A strictly positive efficiency cost of equality therefore provides a criterion for nonconvexity.
Third, we investigate whether the constrained frontier
remains convex beyond the settings of universal risk
aversion and universal risk seeking. In particular,
Theorem~\ref{thm:var_distortion} shows that when one
agent uses Value-at-Risk (VaR), the value function is
convex and admits an explicit representation, regardless
of the distortion function of the other agent or the
distribution of the nonnegative bounded aggregate loss.
Fourth, we study the role of the aggregate loss distribution.
For Bernoulli aggregate risks, Theorem~\ref{thm:bernoulli}
and Corollary~\ref{coro:ber} characterize the lower and
upper boundaries of the risk possibility set through the
convex and concave envelopes of an explicit one-dimensional
function under the stated continuity and strict monotonicity
assumptions. In this setting, the entire risk possibility
set is convex, and its boundary points admit allocations
with at most three payment levels. In contrast, an
analytical counterexample shows that adding a deterministic
component to a Bernoulli loss may destroy convexity even
when both agents have identical smooth and strictly
increasing distortion functions. 

\section{Pareto optimality and distortion risk measures}\label{sec:prelim}

All random variables are defined on an atomless probability space $(\Omega,\mathcal F,\p)$. 
Let $\X$ be a convex cone of random variables on $(\Omega,\mathcal F,\p)$.
We write $L^0$ for the set of all real-valued random variables, 
$L^\infty$ for the bounded ones and 
$L^+$ for the nonnegative bounded
ones.
Let  $\X^{\perp}$ be the  set of all random variables $X\in \X$ such that there exists a standard uniform random variable $U$ independent of $X$.  
 All equalities and  inequalities between vectors  are understood componentwise. Let $n\in \N$ be a positive integer and $[n]=\{1,\dots,n\}$.
 
 Let $\mathcal H$ be the set of all distortion functions, that is,
\begin{align*}
    \mathcal H= \{h:[0,1]\to [0,1] \mid \mbox{$h$ is increasing, $h(0)=0$, $h(1)=1$}\}.
\end{align*}
For $h\in \mathcal{H}$, the corresponding distortion risk measure $\rho_h:\X\to \R$ is the Choquet integral 
\begin{align*}
\rho_{h}(X)=\int X \d  h\circ \p =\int_0^\infty h(\p(X >  x))\d x + \int_{-\infty}^{0} (h(\p(X >  x))-h(1) )\d x. 
\end{align*} 
We recall several notions used throughout the paper. 
For a risk measure $\rho: L^\infty \to \mathbb{R}$, we say that $\rho$ is convex if for all $\lambda\in [0,1]$ and $X, Y\in L^\infty$, $\rho(\lambda X+(1-\lambda)Y)\leq \lambda\rho( X)+ (1-\lambda)\rho(Y)$;
$\rho$ is law-invariant if for $X, Y\in L^\infty$ that have the same distribution under $\mathbb{P}$, $\rho(X)=\rho(Y)$.
For a law-invariant $\rho$, define $\tilde{\rho}:\mathcal M\to\mathbb R$ by $\tilde{\rho}(F)=\rho(X)$, where $\mathcal M$
is the set of distribution functions of $X\in L^\infty$ and 
$X \sim F$, we say that $\rho$ is concave on mixtures if $\tilde{\rho}$ is concave.
The following result connects the shape of the distortion function with
convexity properties of the associated distortion risk measure. Further
equivalent conditions can be found in \cite{wang2020characterization}.
\begin{lemma}[{\citet[Theorem 3]{wang2020characterization}}]\label{p4:lemma:1}
    For $h\in \mathcal{H}$, the following are equivalent: (i) $h$ is concave; (ii) $\rho_h$ is convex; (iii) $\rho_h$ is concave on mixtures.
\end{lemma}

We next introduce the constrained allocation set.
Let $\mathcal V\subseteq (L^0)^n$ be a set of random vectors. For an aggregate risk $X$, define
\begin{equation*}\label{def:allo}
\mathbb{A}_n^{\mathcal V} (X)=\left\{(X_1, \ldots, X_n)\in\mathcal{V}:\sum_{i=1}^{n}X_i=X\right\}.
\end{equation*} 
Thus, $\mathbb A_n^{\mathcal V}(X)$ is the set of feasible allocations of $X$ within the constraint set $\mathcal V$.
We also write $\overline{\mathcal V}_n=\left\{\sum_{i=1}^{n}X_i: (X_1, \ldots, X_n)\in\mathcal{V} \right\}$ and $\overline{\mathcal V}_n^\perp= \overline{\mathcal V}_n \cap \X^\perp.$
Note that $\overline{\mathcal V}_n$
is the set of 
random variables $X$ such that  $\mathbb{A}_n^{\mathcal V}(X)$ is nonempty. 
We say that $\mathcal V$ is \emph{law invariant} if $\mathbf X\in \mathcal V$
implies $\mathbf Y\in \mathcal V$ for all $\mathbf Y\in (L^0)^n$ with $\mathbf Y\laweq \mathbf X$;
$\mathcal V$  is
\emph{mixture-closed}
if it is law invariant and  for $\mathbf X,\mathbf Y\in \mathcal V$
and $A\in \mathcal F$ independent of $(
\mathbf X,\mathbf Y)$,
 we have 
$$
\id_A\mathbf X 
+\id_{A^c} \mathbf Y \in\mathcal V.
$$
In all commonly used models in risk sharing, $\mathcal V$ is convex and mixture-closed. 
For instance,  for $p\in [0,\infty]$, the sets $(L^p)^n$ and $(L^p_+)^n$ are convex and mixture-closed.
Moreover, the set of all random vectors taking values in $[a,b]^n$ for some $a,b\in \R$ 
is convex and mixture-closed.
An allocation $(X_1,\dots,X_n)\in \mathbb{A}_n^{\mathcal V} (X)$ is \emph{Pareto optimal within $\mathcal V$} if   
for any $(Y_1,\dots,Y_n)\in \mathbb{A}_n^{\mathcal V} (X)$, 
\begin{align*}
    \rho_{h_i} (Y_i)\le \rho_{h_i}(X_i) \mbox{~for all $i\in [n]$}  \implies \rho_{h_i}(Y_i) = \rho_{h_i}(X_i)   \mbox{~for all $i\in [n]$}.
\end{align*}
That is, no feasible allocation can reduce the risk
assessment of one agent without increasing that of
another.
Let $\Delta_n$ be the unit simplex in $\R^n$, that is, $\Delta_n=\{(w_1,\dots,w_n) \in [0,1]^n: \sum_{i=1}^n w_i=1\}$.
For $\mathbf w=(w_1,\dots,w_n)\in \Delta_n$ and $X\in \X$, 
an allocation $(X_1,\dots,X_n)\in \mathbb{A}^{\mathcal V} (X)$ is $\mathbf w$-optimal if 
$\sum_{i=1}^n w_i \rho_{h_i}(X_i)\le \sum_{i=1}^n w_i \rho_{h_i}(Y_i)$
for all $(Y_1,\dots,Y_n)\in \mathbb{A}_n^{\mathcal V}(X)$.
Throughout the paper, when the constraint set $\mathcal V$ is fixed, we simply say Pareto optimal and $\mathbf w$-optimal, omitting the phrase ``within $\mathcal V$''. Clearly, if $\mathbf w\in\Delta_n$ has all components strictly positive, then every $\mathbf w$-optimal allocation is Pareto optimal.
However, in nonconvex or constrained settings, a Pareto-optimal allocation may not be supported by any weight vector. One of our main goals is to identify when such a supporting weight exists.
In the unconstrained setting $\mathcal V=(L^\infty)^n$ with monetary risk measures, however, a stronger result is well known.  Every Pareto-optimal allocation is $\mathbf w$-optimal for the equal weight vector $\mathbf w=(1/n,\ldots,1/n)$, as shown in \cite{embrechts2018quantile}.

For $X\in \mathcal{X}$ and $\mathcal V\subseteq (L^0)^n$, the \emph{risk possibility set} is defined by
$$\mathrm{RPS}(X)
=
\left\{
\bigl(\rho_{h_1}(X_1),\cdots, \rho_{h_n}(X_n)\bigr): (X_1, \cdots, X_n)\in \mathbb{A}_n ^{\mathcal V} (X)
\right\},$$ 
and its upper risk set is
\begin{align*}
   \operatorname{RPS}^{\diamond}(X)
=
\{\mathbf x\in\mathbb R^n:\mathbf x\geq \mathbf y
\text{ for some } \mathbf y\in\operatorname{RPS}(X)\}. 
\end{align*}
The \emph{risk possibility frontier}, denote by $\operatorname{RPF}(X)$, is the set of componentwise minimal elements of
$\operatorname{RPS}^{\diamond}(X)$, that is, the set of risk vectors attained by Pareto-optimal allocations.
We also refer to $\mathrm{RPF}(X)$ as the Pareto frontier.
Every point on the Pareto frontier belongs to the boundary of $\mathrm{RPS}^{\diamond}(X)$, although the converse may not hold.
If $\mathrm{RPS}^{\diamond}(X)$ is convex, then every point on the Pareto frontier admits a supporting hyperplane with a nonnegative vector. Consequently, every Pareto-optimal allocation is $\mathbf w$-optimal for some $\mathbf w\in\Delta_n$.

\section{Risk-averse agents and risk-seeking agents}\label{sec:risk-averse-seeking} 

In this section, we study when Pareto-optimal allocations can be supported by weighted-sum problems. 
The key geometric issue is whether the upper risk set is convex. 
For risk-averse agents, this follows from the standard convex risk measure argument and is therefore included mainly as a benchmark. 
The key observation is that an analogous supporting-weight result also holds for risk-seeking agents under some mild conditions. 
The two cases are linked by Lemma~\ref{p4:lemma:1}, which gives the convexity property appropriate to each type of distortion function. The following theorem gives the corresponding supporting-weight characterization.

\begin{theorem}\label{thm:averse_seek}
Let $h_1,\dots,h_n\in \mathcal H$  be continuous  and 
$X\in \overline{\mathcal V}_n^\perp$. 
Suppose one of the two cases: 
\begin{enumerate}[(i)]
    \item $\mathcal V$ is convex 
    and  $h_1,\dots,h_n$  are all concave.
    \item $\mathcal V$ is mixture-closed 
    and  $h_1,\dots,h_n$  are all convex.
\end{enumerate} 
If an allocation $(X_1,\dots,X_n)\in \mathbb A^{\mathcal V}(X)$  is Pareto optimal within $\mathcal V$, then   
it is $\mathbf w$-optimal for some $\mathbf w\in \Delta_{n}$.
Conversely, every $\mathbf w$-optimal allocation with
$w_i>0$ for all $i\in[n]$ is Pareto optimal.
\end{theorem}

\begin{proof}  
For $\mathbf X=(X_1,\dots,X_n)\in \mathbb A^{\mathcal V}(X)$, let $\mathbf r(\mathbf X)=(\rho_{h_1}(X_1),\dots, \rho_{h_n}(X_n))$. 
Write
\begin{align*}
\mathrm{RPS} (X) &=\{\mathbf r(\mathbf X): \mathbf X\in \mathbb A^{\mathcal V}(X)\};~~~~\mathrm{RPS}^{\diamond} (X) =\{ \mathbf x \in \R^n : \mathbf x \ge \mathbf y \mbox{ for some $\mathbf y\in \mathrm{RPS}(X)$}\}.
\end{align*}
It suffices to show that $\mathrm{RPS}^{\diamond}(X) $ is convex and closed, and the desired statement follows by applying  the Hahn--Banach Theorem. 

To show the convexity of  $\mathrm{RPS}^{\diamond}(X) $, 
we will use two well-known properties: (a) if $h$ is concave, then $\rho_h$ is convex; (b) $h$ is convex, then $\rho_h$ is mixture-convex. For these two statements, see \citet[Theorem 3]{wang2020characterization}. 
Take  $\mathbf X,\mathbf Y \in \mathbb{A}_n^{\mathcal V}(X)$, a standard uniform random variable $U$ independent of $\mathbf X,\mathbf Y$, and $\lambda \in [0,1]$. 
It suffices to consider allocations $\mathbf X$ and $\mathbf Y$ such that $(\mathbf X,\mathbf Y)$ and $U$ are independent; see  \citet[Lemma 2]{lauzier2024negatively}.

If $h_1,\dots,h_n$ are concave, then due to the convexity of $\rho_{h_i}$ for $i\in[n]$, 
we have 
$$
\mathbf{r} (\lambda \mathbf X+ (1-\lambda) \mathbf Y )  \le  
\lambda \mathbf{r} ( \mathbf X) + (1-\lambda) \mathbf{r} ( \mathbf Y ).
$$ 
If $h_1,\dots,h_n$ are convex,  then due to the mixture-convexity of $\rho_{h_i}$ for $i\in[n]$,   
$$
\mathbf{r} \left( \id_{\{U\le \lambda\}}  \mathbf X+    \id_{\{U>\lambda\}}  \mathbf Y \right)  \le  
\lambda \mathbf{r} ( \mathbf X) + (1-\lambda) \mathbf{r} ( \mathbf Y ).
$$ 
Since both $\lambda \mathbf X+ (1-\lambda) \mathbf Y  $ and 
$ \id_{\{U\le \lambda\}}  \mathbf X+    \id_{\{U>\lambda\}}  \mathbf Y$ are in $\mathbb{A}_n^{\mathcal V}(X)$, we conclude that in both cases, $\mathrm{RPS}^{\diamond} (X)$ is convex. 
The closedness of $\mathrm{RPS}^{\diamond} (X)$  follows from  \citet[Lemma  3]{lauzier2024negatively}, which uses continuity of $h_1,\dots,h_n$.
The converse statement is straightforward.
\end{proof}

Theorem~\ref{thm:averse_seek} highlights the interaction
between risk preferences and feasibility constraints.
The key requirement is that the constraint set is closed
under the operation used to convexify the attainable
risk region. For risk-averse agents, this operation is
deterministic averaging, whereas for risk-seeking agents
it is probabilistic mixing. Ordinary convexity and
mixture-closedness are therefore the natural conditions
in the two respective settings.
The following remark illustrates the distinction between these two operations.

\begin{remark}
The two cases in Theorem~\ref{thm:averse_seek} rely on
different ways of combining feasible allocations.
To illustrate this distinction, let $X\in (L^+)^\perp$
be nonzero and suppose that both agents use the same
strictly convex distortion function $h$.
Under the constraint set $\mathcal V=(L^+)^2$, consider
the proportional allocation $(X/2,X/2)$ and the randomized
allocation $(X\id_A,X\id_{A^c})$, where $A$ is independent
of $X$ with $\p(A)=1/2$.
By independence and strict convexity of $h$, we have
\begin{align*}
\rho_h(X\id_A)
=\int_0^\infty
h\left(\frac12\p(X>t)\right)\d t
<\frac12\rho_h(X)
=\rho_h(X/2).
\end{align*}
The same inequality holds for $X\id_{A^c}$.
Thus, both agents strictly prefer the randomized allocation
to the proportional allocation. This illustrates the
advantage of probabilistic mixing over deterministic
averaging in risk sharing among risk-seeking agents.
\end{remark}

As shown in Theorem~\ref{thm:averse_seek}, the supporting-weight characterization in the two cases above relies on the  distortion functions sharing the same convexity structure. 
In more general settings, such as risk sharing between a risk-averse agent and a risk-seeking agent, neither of the two convexification arguments applies directly.  
This motivates an alternative approach to Pareto optimality based on a family of constrained optimization problems, which we develop in the next section.

\section{Equivalent formulations in the case of two agents}\label{sec:two-agents}
 
In this section, we restrict attention to the two-agent case with 
$\mathcal V=(L^+)^2$ and a nonnegative aggregate risk $X\geq 0$. 
Admissible allocations are therefore of the form $(Y,X-Y)$ with $0\leq Y\leq X$. 
The following theorem provides an equivalent formulation of Pareto optimality in the two-agent case, reducing the problem to a one-parameter family of constrained optimization problems.

\begin{theorem}
\label{thm:full_chac_pare}
    Let $\mathcal V=(L^+)^2$ and $X\in L^+$.
    Suppose that $h_1,h_2\in\mathcal H$ and that $h_2$ is strictly increasing. For an allocation $(Y^*,X-Y^*)\in\mathbb A_2^{\mathcal V}(X)$, the following statements are equivalent.
    \begin{itemize}
        \item[i)] $(Y^*, X-Y^*)$ is Pareto optimal within $\mathcal V$ .
        \item[ii)] There exists some $ \lambda \geq 0$ such that $Y^*$ solves the problem
        \begin{align*}
        \left(\mathcal{P}_\lambda\right) \quad \inf_{0\leq Y\leq X}\left\{\rho_{h_2}(X-Y): \rho_{h_1}(Y) \leq \lambda\right\}.
        \end{align*}
        \item[iii)] There exists some $ \lambda \geq 0$ such that $Y^*$ solves the problem
        \begin{align*}
    (\tilde{\mathcal{P}}_\lambda)\quad \inf_{0\leq Y\leq X}\left\{\rho_{h_2}(X-Y): \rho_{h_1}(Y) = \lambda\right\}.
        \end{align*}
    \end{itemize}
\end{theorem}
\begin{proof}
    $i)\Rightarrow ii)$. Suppose that $(Y^*, X-Y^*)$ is Pareto optimal and let $\lambda^*=\rho_{h_1}(Y^*)$. We show that $Y^*$ solves $({\mathcal{P}}_{\lambda^*})$. Assume, by contradiction, that $Y^*$ is not optimal for $({\mathcal{P}}_{\lambda^*})$. Then there exists $0\leq Y\leq X$ such that $\rho_{h_2}(X-Y)<\rho_{h_2}(X-Y^*)$ and $\rho_{h_1}(Y)\leq \rho_{h_1}(Y^*)$, contradicting Pareto optimality of $(Y^*, X-Y^*)$.

      $ii)\Rightarrow i)$. Suppose that  $Y^*$ solves $({\mathcal{P}}_{\lambda})$ for some $\lambda \geq 0$.
      Then we show that $(Y^*, X-Y^*)$ is Pareto optimal.
      Assume, by contradiction, that $(Y^*, X-Y^*)$ is not Pareto optimal. Then there exists $0\leq Y\leq X$ such that $\rho_{h_2}(X-Y)\leq\rho_{h_2}(X-Y^*)$ and $\rho_{h_1}(Y)\leq \rho_{h_1}(Y^*)$ with at least one strict inequality. If the first inequality is strict, then it immediately contradicts with optimality of $Y^*$ for $({\mathcal{P}}_{\lambda})$, since $\rho_{h_1}(Y)\leq\rho_{h_1}(Y^*)\leq\lambda$. Thus, $\rho_{h_2}(X-Y)=\rho_{h_2}(X-Y^*)$ and $\rho_{h_1}(Y)< \rho_{h_1}(Y^*)$. Let
      \begin{align*}
        M=\|X-Y\|_{\infty} \ \text{and}\ \varepsilon \in \left(0,\min \left\{1, \frac{\rho_{h_1}(Y^*)-\rho_{h_1}(Y)}{2M}\right\}\right).
    \end{align*}
    Note that $M>0$ since otherwise $X= Y$ a.s.,  and monotonicity of $h_1$
    would imply $\rho_{h_1}(Y)= \rho_{h_1}(X)\geq \rho_{h_1}(Y^*)$, contradicting  
   $\rho_{h_1}(Y)< \rho_{h_1}(Y^*)$.
    Define $\tilde{Y}=Y+\varepsilon (X-Y)$.
    Clearly, $0\leq \tilde{Y}\leq X$.
    By Lipschitz continuity of $\rho_{h_2}$, we have
    \begin{align*}
        \rho_{h_1}(\tilde{Y})\leq \rho_{h_1}(Y)+\varepsilon M<  \rho_{h_1}(Y)+\frac{\rho_{h_1}(Y^*)-\rho_{h_1}(Y)}{2}<\rho_{h_1}(Y^*)\leq \lambda,
    \end{align*}
    which implies that $\tilde{Y}$ is feasible for $(\mathcal{P}_{\lambda})$.
    Moreover, since $h_2$ is strictly increasing and
    $\p(X>Y)>0$, we have $\rho_{h_2}(X-Y)>0$.
    By positive homogeneity,
    \begin{align*}
        \rho_{h_2}(X-\tilde{Y})
        =(1-\varepsilon)\rho_{h_2}(X-Y)
        <\rho_{h_2}(X-Y)
        =\rho_{h_2}(X-Y^*),
    \end{align*}
    contradicting the optimality of $Y^*$ for
    $(\mathcal{P}_{\lambda})$.

    $ii)\Leftrightarrow iii)$. Suppose that $Y^*$ solves $\left(\mathcal{P}_{\lambda_0}\right)$ for some $\lambda_0\geq 0$. Set $\lambda^*=\rho_{h_1}(Y^*)\leq \lambda_0$. Then $Y^*$ is feasible for $(\tilde{\mathcal{P}}_{\lambda^*})$. Assume, by contradiction, that $Y^*$ is not optimal for $(\tilde{\mathcal{P}}_{\lambda^*})$. Then there exists $0\leq Y\leq X$ such that 
    $\rho_{h_1}(Y)=\lambda^*$ and
    $\rho_{h_2}(X-Y)<\rho_{h_2}(X-Y^*)$.
    Since $\lambda^*\leq\lambda_0$, the allocation $Y$
    is also feasible for $(\mathcal{P}_{\lambda_0})$, contradicting the optimality of $Y^*$ for $(\mathcal{P}_{\lambda_0})$.

    Conversely, suppose that $Y^*$ solves $(\tilde{\mathcal{P}}_{\lambda^*})$ for some $\lambda^*\geq 0$. We show that $Y^*$ also solves $\left({\mathcal{P}}_{\lambda^*}\right)$. Assume, by contradiction, that $Y^*$ is not optimal $\left({\mathcal{P}}_{\lambda^*}\right)$. Then there exists $0\leq Y\leq X$ such that $\rho_{h_1}(Y)\leq \lambda^*$ and $\rho_{h_2}(X-Y)<\rho_{h_2}(X-Y^*)$. If $\rho_{h_1}(Y)= \lambda^*$, this contradicts with optimality of $Y^*$ for  $(\tilde{\mathcal{P}}_{\lambda^*})$. Hence, $\rho_{h_1}(Y)< \lambda^*$. Define $\tilde{Y}_t=Y+t(X-Y).$
    It is trivial to see that $0\leq \tilde{Y}_t \leq X$ and the mapping $t\mapsto\rho_{h_1}(\tilde{Y}_t)$ is nondecreasing and continuous. 
    Since
    \begin{align*}
        \rho_{h_1}(\tilde{Y}_0)
        =\rho_{h_1}(Y)<\lambda^*
        \leq\rho_{h_1}(X)
        =\rho_{h_1}(\tilde{Y}_1),
    \end{align*}
    there exists $t^*\in(0,1]$ such that
    $\rho_{h_1}(\tilde{Y}_{t^*})=\lambda^*$.
    Define $\tilde{Y}=\tilde{Y}_{t^*}$. Then $X-\tilde{Y}=(1-t^*)(X-Y)$.
    Since $t^*>0$ and $X-Y\geq 0$, we have
    $0\leq X-\tilde{Y}\leq X-Y$.
    By monotonicity of $\rho_{h_2}$,
    \begin{align*}
        \rho_{h_2}(X-\tilde{Y})
        \leq\rho_{h_2}(X-Y)
        <\rho_{h_2}(X-Y^*),
    \end{align*}
    contradicting the optimality of $Y^*$ for $(\tilde{\mathcal{P}}_{\lambda^*})$.
    This completes the proof.
\end{proof}

Theorem~\ref{thm:full_chac_pare} shows that, in the two-agent case, Pareto optimality can be studied through the value function 
\begin{align}\label{eq:phi}
\phi(\lambda)
=\inf\left\{
\rho_{h_2}(X-Y):
0\leq Y\leq X,\ 
\rho_{h_1}(Y)=\lambda
\right\},\  \lambda\in [0,\rho_{h_1}(X)].
\end{align}
Under the assumptions of Theorem~\ref{thm:full_chac_pare},
every Pareto-optimal allocation solves the above optimization problem for some $\lambda$, and conversely, every optimizer of this problem is Pareto optimal.
Hence, the Pareto frontier consists precisely of the points $(\lambda,\phi(\lambda))$ for which the infimum defining
$\phi(\lambda)$ is attained.
In particular, if the infimum is attained for every
$\lambda\in[0,\rho_{h_1}(X)]$, then the Pareto frontier coincides with the graph of $\phi$.
The value function $\phi$ also provides a direct connection between Pareto optimality and weighted-sum optimization.
For any $\alpha\in[0,1]$, we have
\begin{align*}
\inf_{0\leq Y\leq X}
\left\{
\alpha\rho_{h_1}(Y)+(1-\alpha)\rho_{h_2}(X-Y)
\right\}=
\inf_{\lambda\in[0,\rho_{h_1}(X)]}
\left\{\alpha\lambda+(1-\alpha)\phi(\lambda)\right\}.
\end{align*}
When $\phi$ is convex, every Pareto-optimal allocation
is $\mathbf w$-optimal for some $\mathbf w\in\Delta_2$,
as each point on the Pareto frontier admits a supporting
line. In contrast, when $\phi$ is nonconvex, points on
its graph that lie strictly above its lower convex envelope
cannot be recovered through weighted-sum optimization.
If the infimum defining $\phi$ is attained at such a point,
the corresponding allocation is Pareto optimal but is not
$\mathbf w$-optimal for any $\mathbf w\in\Delta_2$.

We next consider the case of homogeneous preferences, where
both agents use the same distortion function. In this setting,
a natural question is whether minimizing the aggregate risk
assessment is compatible with equality of individual risk
assessments. The following proposition relates these two
objectives to the convexity of the frontier function $\phi$.

\begin{proposition}\label{prop:homogeneous-equality}
Let $X\in L^+$ and suppose that $h_1=h_2=h$, where
$h\in\mathcal H$ is continuous and strictly increasing.
Let $\lambda^*$ be the unique solution to
$\phi(\lambda)=\lambda$ on $[0,\rho_h(X)]$. Then
\begin{align}\label{eq:equal-risk}
\inf_{0\leq Y\leq X}
\left\{
\rho_h(Y)+\rho_h(X-Y):
\rho_h(Y)=\rho_h(X-Y)
\right\}
=2\lambda^*.
\end{align}
Moreover, if $\phi$ is convex, then
\begin{align}\label{eq:equal-risk-efficiency}
\inf_{0\leq Y\leq X}
\left\{
\rho_h(Y)+\rho_h(X-Y)
\right\}
=2\lambda^*.
\end{align}
\end{proposition}

\begin{proof}
By continuity and monotonicity of $\phi$, together with
$\phi(0)=\rho_h(X)$ and $\phi(\rho_h(X))=0$,
there exists a unique $\lambda^*\in[0,\rho_h(X)]$
such that $\phi(\lambda^*)=\lambda^*$.
We first establish \eqref{eq:equal-risk}.
For any feasible allocation $(Y,X-Y)$ satisfying
$\rho_h(Y)=\rho_h(X-Y)=\lambda$, we have
$\phi(\lambda)\leq\lambda$ by the definition of $\phi$.
Since $\phi$ is nonincreasing and
$\phi(\lambda^*)=\lambda^*$, it follows that
$\lambda\geq\lambda^*$. Hence,
\begin{align*}
\inf_{0\leq Y\leq X}
\left\{
\rho_h(Y)+\rho_h(X-Y):
\rho_h(Y)=\rho_h(X-Y)
\right\}
\geq 2\lambda^*.
\end{align*}
For the reverse inequality, for any $\varepsilon>0$,
there exists $0\leq Y\leq X$ such that
\begin{align*}
\rho_h(Y)=\lambda^*
\quad\text{and}\quad
\lambda^*\leq\rho_h(X-Y)\leq\lambda^*+\varepsilon.
\end{align*}
Define $Y_t=Y+t(X-Y)$ for $t\in[0,1]$.
By continuity of the mappings
$t\mapsto\rho_h(Y_t)$ and
$t\mapsto\rho_h(X-Y_t)$, there exists $t^*\in[0,1]$
such that
$\rho_h(Y_{t^*})=\rho_h(X-Y_{t^*})$.
Moreover, by monotonicity of $\rho_h$, we have
$\rho_h(Y_{t^*})
=\rho_h(X-Y_{t^*})
\leq\rho_h(X-Y)
\leq\lambda^*+\varepsilon$.
Letting $\varepsilon\downarrow0$ establishes
the reverse inequality in \eqref{eq:equal-risk}.

Now suppose that $\phi$ is convex.
For any feasible allocation $(Y,X-Y)$, let
$a=\rho_h(Y)$ and $b=\rho_h(X-Y)$.
Since both agents use the same distortion function,
the risk pairs $(a,b)$ and $(b,a)$ are both attainable.
Thus, $\phi(a)\leq b$ and $\phi(b)\leq a$.
By convexity of $\phi$, we have
\begin{align*}
\phi\left(\frac{a+b}{2}\right)
\leq\frac{\phi(a)+\phi(b)}{2}
\leq\frac{a+b}{2}.
\end{align*}
Since $\phi$ is nonincreasing and
$\phi(\lambda^*)=\lambda^*$, it follows that
$(a+b)/2\geq\lambda^*$. Consequently, $\rho_h(Y)+\rho_h(X-Y)\geq2\lambda^*$.
Taking the infimum over all feasible allocations gives
the lower bound in \eqref{eq:equal-risk-efficiency},
whereas the reverse inequality follows directly from \eqref{eq:equal-risk}.
This completes the proof.
\end{proof}

When agents have identical risk preferences, neither
agent has a preference-based advantage over the other.
It is therefore natural for a social planner to minimize
the sum of their risk assessments while maintaining
equality between them.
The intuition behind Proposition~\ref{prop:homogeneous-equality}
is that any feasible risk pair $(a,b)$ has a symmetric
counterpart $(b,a)$ with the same aggregate risk
assessment. Convexity of $\phi$ ensures that the frontier
lies on or below their midpoint
$((a+b)/2,(a+b)/2)$, implying that $2\lambda^*\leq a+b$.
Thus, equality can be imposed without sacrificing
aggregate efficiency.

This observation also provides a useful criterion for establishing the nonconvexity of $\phi$. By
\eqref{eq:equal-risk-efficiency}, if
\begin{align*}
\inf_{0\leq Y\leq X}
\left\{\rho_h(Y)+\rho_h(X-Y)\right\}<2\lambda^*,
\end{align*}
then $\phi$ must be nonconvex. In other words, if the social planner has to sacrifice aggregate efficiency
to achieve equality of individual risk assessments,
the frontier cannot be convex.

Regarding the convexity of $\phi$, a central question
is whether the frontier remains convex under more general
risk preferences, beyond the settings in which all agents
are risk averse or all agents are risk seeking.
In the following sections, we address this question
by examining, in several special cases, how the shape
of the distortion functions and the distribution of the
aggregate loss affect the convexity of $\phi$.

\section{Risk sharing with Value-at-Risk}

We next consider the case where one agent uses
Value-at-Risk (VaR), while the other uses an arbitrary
distortion risk measure. Although VaR is generally
nonconvex, we show that the corresponding budget-constrained
value function admits an explicit representation and
is convex, as shown in Theorem \ref{thm:var_distortion}.
For $\alpha\in(0,1)$, Value-at-Risk is defined by
\[
\VaR_\alpha(Z)
=
\inf\left\{
z\in\mathbb R:
\mathbb P(Z\leq z)\geq 1-\alpha
\right\},
\]
which corresponds to the distortion function $h_\alpha(p)=\id_{\{p>\alpha\}}$, $p\in[0,1]$.

\begin{theorem}\label{thm:var_distortion}
Let $X\in L^\infty_+$ and 
$\alpha\in(0,1)$, and let $h\in\mathcal H$.
Define
\[
\phi(\lambda)
=
\inf\left\{
\rho_h(X-Y):
0\leq Y\leq X,\;
\VaR_\alpha(Y)\leq\lambda
\right\},
\qquad \lambda\geq0.
\]
Then it follows that 
\begin{equation}\label{eq:var_distortion_value}
\phi(\lambda)
=
\int_\lambda^\infty
h\left(
(\mathbb P(X>s)-\alpha)_+
\right)\,\d s.
\end{equation}
Moreover, the infimum is attained by
\begin{equation}\label{eq:var-optimal-allocation}
Y_\lambda^*
=
X\id_{B_\alpha}
+
(X\wedge\lambda)\id_{B_\alpha^c},
\end{equation}
where 
$B_\alpha$ is any event such that
$\mathbb P(B_\alpha)=\alpha$ and
$\{X>q_\alpha\}\subseteq B_\alpha
\subseteq\{X\geq q_\alpha\}$, with $q_\alpha=\VaR_\alpha(X)$.
In particular, $\phi$ is continuous,
nonincreasing, and convex on $[0,\infty)$.
\end{theorem}

\begin{proof}
We first establish \eqref{eq:var_distortion_value}.
Under the adopted quantile convention, we have
$\VaR_\alpha(Y)\leq\lambda
\Leftrightarrow
\mathbb P(Y>\lambda)\leq\alpha$.
Let $Y$ be any feasible allocation. For every $t\geq0$, since $\{X>\lambda+t\}\cap\{Y\leq\lambda\}
\subseteq\{X-Y>t\}$, we have 
\begin{align*}
\mathbb P(X-Y>t)
\geq
\mathbb P(X>\lambda+t,\ Y\leq\lambda)
\geq
\bigl(\mathbb P(X>\lambda+t)-\alpha\bigr)_+.
\end{align*}
By monotonicity of $h$, it follows that
\begin{align*}
\rho_h(X-Y)
\geq
\int_0^\infty
h\left(
(\mathbb P(X>\lambda+t)-\alpha)_+
\right)\,\d t
=
\int_\lambda^\infty
h\left(
(\mathbb P(X>s)-\alpha)_+
\right)\,\d s.
\end{align*}
Taking the infimum over all feasible allocations
gives
\begin{equation}\label{eq:lower_bound}
\phi(\lambda)
\geq
\int_\lambda^\infty
h\left(
(\mathbb P(X>s)-\alpha)_+
\right)\,\d s.
\end{equation}

For the reverse inequality, by atomlessness,
choose a threshold $q_\alpha$ and an event
$B_\alpha$ such that $\{X>q_\alpha\}\subseteq B_\alpha
\subseteq\{X\geq q_\alpha\}
$ and $\mathbb P(B_\alpha)=\alpha$.
It follows that $\mathbb P(X>s,B_\alpha^c)
=(\mathbb P(X>s)-\alpha)_+$, $s\geq0$.
Define $Y_\lambda^*
=X\id_{B_\alpha}+(X\wedge\lambda)\id_{B_\alpha^c}$.
Then $0\leq Y_\lambda^*\leq X$ and $\mathbb P(Y_\lambda^*>\lambda)
\leq\mathbb P(B_\alpha)=\alpha$,
so $Y_\lambda^*$ is feasible.
Moreover, $X-Y_\lambda^*=(X-\lambda)_+\id_{B_\alpha^c}$.
Hence,
\begin{align*}
\rho_h(X-Y_\lambda^*)
=\int_0^\infty
h\left(
\mathbb P(X>\lambda+t,B_\alpha^c)
\right)\,\d t
=\int_\lambda^\infty
h\left(
(\mathbb P(X>s)-\alpha)_+
\right)\,\d s.
\end{align*}
Together with \eqref{eq:lower_bound},
this proves \eqref{eq:var_distortion_value}
and shows that the infimum is attained.

Finally, let $g(s)=h\left(
(\mathbb P(X>s)-\alpha)_+
\right)$.
Since $h$ is increasing and
$s\mapsto\mathbb P(X>s)$ is nonincreasing,
$g$ is nonnegative and nonincreasing.
For any $0\leq a<b<c$, we have
\[
\frac{1}{b-a}\int_a^b g(s)\,\d s
\geq g(b)
\geq
\frac{1}{c-b}\int_b^c g(s)\,\d s.
\]
Consequently,
\begin{align*}
\frac{\phi(b)-\phi(a)}{b-a}
=
-\frac{1}{b-a}\int_a^b g(s)\,\d s
\leq
-\frac{1}{c-b}\int_b^c g(s)\,\d s
=
\frac{\phi(c)-\phi(b)}{c-b}.
\end{align*}
Thus, $\phi$ is convex. Moreover, since
$0\leq g\leq1$, for any $0\leq a<b$, $0\leq\phi(a)-\phi(b)
=
\int_a^b g(s)\,\d s
\leq b-a$.
Hence, $\phi$ is nonincreasing and
Lipschitz continuous, and therefore continuous.
\end{proof}

A notable feature of Theorem~\ref{thm:var_distortion} is that the convexity of $\phi$ depends neither on
the distortion function of the second agent nor on
the distribution of the aggregate loss.

The optimal allocation in \eqref{eq:var-optimal-allocation}
also admits a natural interpretation. Since VaR does not account for the severity of losses beyond its quantile threshold, it is optimal to assign the entire aggregate loss to the VaR agent in the worst $\alpha$ proportion of outcomes. In the remaining outcomes, the VaR agent absorbs as much of the loss as possible without exceeding the risk budget $\lambda$. The second agent therefore bears only the losses exceeding $\lambda$ outside the worst $\alpha$ proportion of outcomes.
As $\lambda$ increases, the VaR agent can absorb more
of the aggregate loss, thereby reducing the risk
assessment of the second agent. However, the marginal
benefit of increasing $\lambda$ decreases as fewer
outcomes remain in which the second agent bears a
positive loss. This explains the convexity of $\phi$
in \eqref{eq:var_distortion_value}.

We now specialize Theorem~\ref{thm:var_distortion} to
the case where both agents use VaR, possibly at different
probability levels. In this setting, the integral
representation of the value function reduces to a simple piecewise-linear form.
\begin{corollary}
\label{cor:var_var}
Let $X\in L^\infty_+$ and 
$\alpha,\beta\in(0,1)$.
For $\lambda\in[0,\VaR_\alpha(X)]$, define
\[
\begin{aligned}
L(\lambda)
=
\inf\left\{
\VaR_\beta(X-Y):
0\leq Y\leq X,\;
\VaR_\alpha(Y)=\lambda
\right\}.
\end{aligned}
\]
Then it holds that 
\begin{equation}\label{eq:var_var_lower}
L(\lambda)
=
\begin{cases}
\bigl(\VaR_{\alpha+\beta}(X)-\lambda\bigr)_+,
&\alpha+\beta<1,\\
0,&\alpha+\beta\geq1.
\end{cases}
\end{equation}
In particular, $L$ is continuous,
nonincreasing, and convex, and the
infimum defining $L(\lambda)$ is attained.

\end{corollary}

\begin{proof}
We first establish \eqref{eq:var_var_lower}.
Under the adopted quantile convention,
$\VaR_\beta$ corresponds to the distortion
$h_\beta(p)=\id_{\{p>\beta\}}$.
By Theorem~\ref{thm:var_distortion}, if
$\alpha+\beta<1$, then
\begin{align*}
L(\lambda)=\int_\lambda^\infty
h_\beta\left(
(\mathbb P(X>s)-\alpha)_+
\right)\,\d s
=
\int_\lambda^\infty
\id_{\{\mathbb P(X>s)>\alpha+\beta\}}
\,\d s
=(\VaR_{\alpha+\beta}(X)-\lambda)_+.
\end{align*}
If $\alpha+\beta\geq1$, the integrand
vanishes identically, so $L(\lambda)=0$.
Let $q_\alpha=\VaR_\alpha(X)$.
By atomlessness, there exists an event
$B_\alpha$ satisfying
$\{X>q_\alpha\}\subseteq B_\alpha
\subseteq\{X\geq q_\alpha\}$,
$\mathbb P(B_\alpha)=\alpha.$
Consequently, $\mathbb P(X>s,B_\alpha^c)
=(\mathbb P(X>s)-\alpha)_+$, $s\geq0$.
By Theorem~\ref{thm:var_distortion}, the allocation $Y_\lambda^*
=X\id_{B_\alpha}+(X\wedge\lambda)\id_{B_\alpha^c}$ attains \eqref{eq:var_var_lower}.
\end{proof}

Note that the distortion function of VaR is not strictly increasing,
and hence the graph of $L$ does not necessarily coincide
with the Pareto frontier. When $\alpha+\beta<1$, the
points on the horizontal part of the graph beyond
$\VaR_{\alpha+\beta}(X)$ are dominated by
$(\VaR_{\alpha+\beta}(X),0)$.
Consequently, the Pareto frontier is given by
\begin{align*}
\operatorname{RPF}(X)
=
\begin{cases}
\left\{(\lambda,\VaR_{\alpha+\beta}(X)-\lambda):
\lambda\in[0,\VaR_{\alpha+\beta}(X)]\right\},
& \alpha+\beta<1,\\
\{(0,0)\},
& \alpha+\beta\geq1.
\end{cases}
\end{align*}

Although Corollary~\ref{cor:var_var} establishes the
convexity of the lower boundary of the risk possibility
set, the risk possibility set itself may not be convex.
The following example illustrates this by explicitly characterizing the risk possibility set when
both agents use VaR and the aggregate loss follows a
two-point distribution.

\begin{example}
\label{ex:nonconvex-var-region}
Let $A$ be an event with $\mathbb P(A)=1/2$
on an atomless probability space, and let $X=\id_{A^c}+2\id_A$.
Suppose that both agents use $\VaR_{0.3}$.
For $\lambda\in[0,2]$, define
$$
\begin{aligned}
L(\lambda)
&=
\inf\left\{
\VaR_{0.3}(X-Y):
0\leq Y\leq X,\;
\VaR_{0.3}(Y)=\lambda
\right\},\\
U(\lambda)
&=
\sup\left\{
\VaR_{0.3}(X-Y):
0\leq Y\leq X,\;
\VaR_{0.3}(Y)=\lambda
\right\}.
\end{aligned}
$$
Then
\begin{equation}\label{eq:nonconvex-var-bounds}
L(\lambda)=(1-\lambda)_+,
\qquad
U(\lambda)=
\begin{cases}
2, & 0\leq\lambda\leq1,\\
1, & 1<\lambda\leq2.
\end{cases}
\end{equation}
Moreover, every value between $L(\lambda)$
and $U(\lambda)$ is attainable. Consequently,
\begin{equation}\label{eq:nonconvex-var-region}
\begin{aligned}
\mathrm{RPS}(X)
=\left\{
(\lambda,\mu):
0\leq\lambda\leq2,\;
L(\lambda)\leq\mu\leq U(\lambda)
\right\}.
\end{aligned}
\end{equation}
The geometry of $\mathrm{RPS}(X)$ is illustrated in
Figure~\ref{fig:nonconvex-var-rps}. The green curve
represents the lower boundary $L$, while the blue
segments represent the upper boundary and the vertical
boundary of the attainable region. 
To see that $\mathrm{RPS}(X)$ is nonconvex, consider the allocations
$$
\left(
\frac12\id_{A^c}+2\id_A,\,
\frac12\id_{A^c}
\right)
\quad\text{and}\quad
\left(
\frac12\id_{A^c},\,
\frac12\id_{A^c}+2\id_A
\right),
$$
which attain the risk pairs $P_a=\left(2,1/2\right)$ and $P_b=\left(1/2,2\right)$,
respectively. However, their midpoint
$M=1/2P_a+1/2P_b
=\left(5/4,5/4\right)$
does not belong to $\mathrm{RPS}(X)$,
since both coordinates exceed $1$.
Thus, $\mathrm{RPS}(X)$ is
nonconvex, even though its lower boundary is convex.
Note that the Pareto frontier is only the line segment
$\mathrm{RPF}(X)
=\left\{(\lambda,1-\lambda):\lambda\in[0,1]\right\}$, namely the decreasing part of the green boundary.
A proof of \eqref{eq:nonconvex-var-bounds} and
\eqref{eq:nonconvex-var-region} is provided in
Appendix~\ref{app:nonconvex-var-region}.

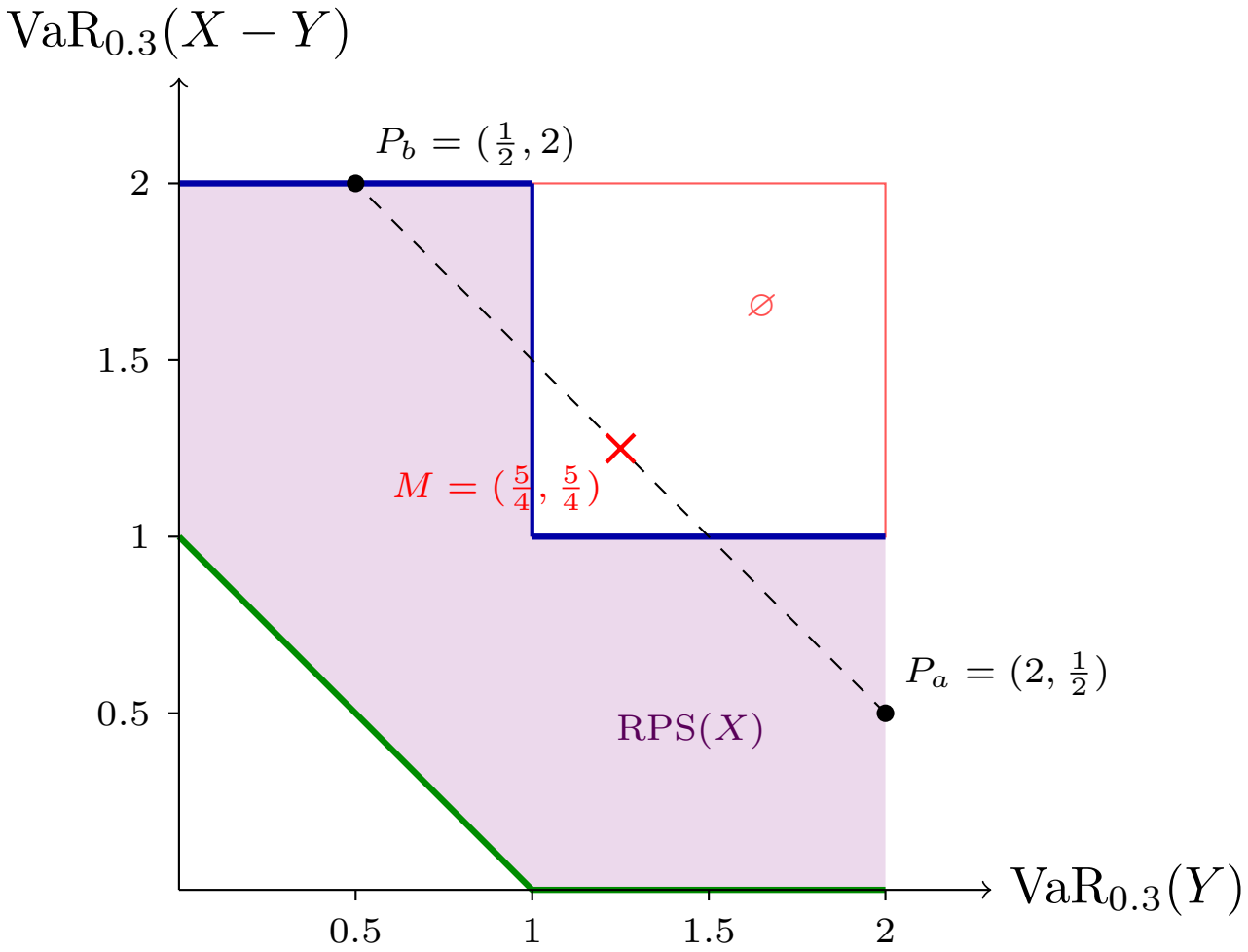
\begin{figure}[t]
\centering
\begin{tikzpicture}[scale=2.4]
  \fill[violet!15]
    (0,1)--(1,0)--(2,0)--(2,1)--
    (1,1)--(1,2)--(0,2)--cycle;
  \node[violet!70!black] at (1.45,0.45)
    {\scriptsize $\mathrm{RPS}(X)$};

  \draw[red!65] (1,1) rectangle (2,2);
  \node[red!70] at (1.65,1.65)
    {\scriptsize $\varnothing$};

  \draw[green!55!black,very thick]
    (0,1)--(1,0)--(2,0);

  \draw[blue!65!black,very thick]
    (0,2)--(1,2);
  \draw[blue!65!black,very thick]
    (1,1)--(2,1);

  \draw[blue!65!black,thick]
    (1,1)--(1,2);

  \draw[dashed] (2,0.5)--(0.5,2);

  \draw[->] (0,0)--(2.3,0)
    node[right] {$\VaR_{0.3}(Y)$};
  \draw[->] (0,0)--(0,2.3)
    node[above] {$\VaR_{0.3}(X-Y)$};

  \foreach \v in {0.5,1,1.5,2}{
    \draw (\v,0)--(\v,-0.03)
      node[below]{\scriptsize $\v$};
    \draw (0,\v)--(-0.03,\v)
      node[left]{\scriptsize $\v$};
  }

  \fill (2,0.5) circle (0.025)
    node[above right]
    {\scriptsize $P_a=(2,\tfrac12)$};
  \fill (0.5,2) circle (0.025)
    node[above right]
    {\scriptsize $P_b=(\tfrac12,2)$};

  \draw[red,thick]
    (1.21,1.21)--(1.29,1.29)
    (1.21,1.29)--(1.29,1.21);
  \node[red] at (1.25,1.25) [below left]
    {\scriptsize $M=(\tfrac54,\tfrac54)$};
\end{tikzpicture}
\caption{The non-convex VaR-VaR risk possibility set
$\mathrm{RPS}(X)$ in
Example~\ref{ex:nonconvex-var-region}.
}
\label{fig:nonconvex-var-rps}
\end{figure}
\end{example}

It is also worth noting that, although $\mathrm{RPS}(X)$
is nonconvex, its upper risk possibility set
\[
\mathrm{RPS}(X)+\mathbb R_+^2
=
\left\{
(\lambda,\mu)\in\mathbb R_+^2:
\lambda+\mu\geq1
\right\}
\]
is convex. This illustrates that convexity of the upper
risk possibility set, rather than convexity of the
risk possibility set itself, is the relevant property
for the supporting-weight characterization of
Pareto-optimal allocations.

\section{Risk sharing with Bernoulli aggregate risks}
\label{sec:bernoulli}

In this section, we consider a Bernoulli aggregate
risk $X=\id_A$, where $A\in\mathcal F$ and
$p=\p(A)$, under the constraint set
$\mathcal V=(L^+)^2$.
Since $0\leq Y\leq X$, the allocation $Y$ vanishes
on $A^c$ and takes values in $[0,1]$ on $A$.
The problem therefore reduces to deciding how the
loss on $A$ is shared between the two agents.
The following theorem characterizes $\phi$ through
the convex envelope of an explicit one-dimensional
function and provides the corresponding optimal
allocation structure.

\begin{theorem}\label{thm:bernoulli}
    Let $\mathcal V=(L^+)^2$ and $X=\id_A$ with
$p=\mathbb P(A)$. Suppose that $h_1,h_2\in\mathcal H$
are continuous and that $h_1$ is strictly increasing.
Then, for every $\lambda\in[0,h_1(p)]$, we have
$\phi(\lambda)=\delta(\lambda)$, where $\delta$ is
the convex envelope on $[0,h_1(p)]$ of the function
\begin{align}\label{eq:function}
\psi(t)=h_2(p-h_1^{-1}(t)),
\qquad t\in[0,h_1(p)].
\end{align}
Moreover, for every $\lambda\in[0,h_1(p)]$, there exists
an optimal allocation
$(Y^*,X-Y^*)\in\mathbb A_2^{\mathcal V}(X)$
with $\rho_{h_1}(Y^*)=\lambda$ and
$\rho_{h_2}(X-Y^*)=\delta(\lambda)$, where
\begin{align}\label{eq:allocation_ber}
Y^*=\id_{B_2}+\theta\,\id_{B_1\setminus B_2},
\end{align}
for some measurable sets $B_2\subseteq B_1\subseteq A$
and some $\theta\in[0,1]$.
\end{theorem}
\begin{proof}
Since $0\le Y\le X=\id_A$, we have $0\le Y\le 1$ and $Y=0$ on $A^c$. Hence, 
\begin{align*}
    0\le \rho_{h_1}(Y)\le \rho_{h_1}(\id_A)=h_1(p).
\end{align*}
Fix $\lambda\in[0,h_1(p)]$. For $Y$ with $0\le Y\le \id_A$, define
$q(t)=\mathbb{P}(Y>t)$ and $x(t)=h_1(q(t))$ for $t\in[0,1]$.
Then $q$ is nonincreasing, right-continuous, and $0\le q(t)\le p,\  t\in[0,1]$.  By definition, we have $\rho_{h_1}(Y)=\int_0^1 x(t)\,\d t.$
Moreover,
\begin{align*}
    \rho_{h_2}(X-Y)&=\int_0^1 h_2(\p(\id_A-Y\geq t))\,\d t
    =\int_0^1 h_2(\p(A\cap\{Y\leq1-t\}))\,\d t
    \\&= \int_0^1 h_2(p-\p(Y>1-t))\,\d t
    =\int_0^1 h_2(p-\p(Y>s))\,\d s
    =\int_0^1 \psi(x(s))\,\d s.
\end{align*}
The third equality holds since $\left\{Y>1-t\right\}\subset A$.
Therefore, 
\begin{align*}
    \phi(\lambda)=\inf\left\{
\int_0^1 \psi(x(s))\,ds:
\int_0^1 x(s)\,ds=\lambda,\ 
x:[0,1]\to[0,h_1(p)]\ \text{nonincreasing}
\right\}.
\end{align*}
Let $\delta$ be the convex envelope of $\psi$ on $[0,h_1(p)]$. Since $\delta\leq \psi$,
for every admissible $x$,
\begin{align*}
    \int_0^1 \psi(x(s))\,\d s \geq
\int_0^1 \delta(x(s))\,\d s \geq \delta\!\left(\int_0^1 x(s)\,\d s\right)
=\delta(\lambda),
\end{align*}
where the second inequality follows Jensen inequality.
Hence $\phi(\lambda)\ge \delta(\lambda)$.

Then we show the opposite direction. Fix $\lambda\in[0,h_1(p)]$. Since $\delta$ is the convex envelope of $\psi$, there exist $x_1,x_2\in[0,h_1(p)]$ with $x_2\ge x_1$
and $\theta\in[0,1]$
such that
\begin{align*}
   \lambda=\theta x_2+(1-\theta)x_1,
\qquad
\delta(\lambda)=\theta\psi(x_2)+(1-\theta)\psi(x_1). 
\end{align*}
 Let $q_i=h_1^{-1}(x_i), i=1,2.$
Then $0\le q_1\le q_2\le p$.
By atomlessness, choose measurable sets $B_2\subseteq B_1\subseteq A$ such that $\mathbb{P}(B_1)=q_2$ and $\mathbb{P}(B_2)=q_1.$
Define $Y^*=\id_{B_2}+\theta\,\id_{B_1\setminus B_2}$.
Then $0\le Y^*\le \id_A$, so $Y^*\in \mathcal{V}$. Moreover, for $t\in[0,1]$,
\begin{align*}
\mathbb{P}(Y^*>t)=
\begin{cases}
q_2, & 0\le t<\theta,\\[1mm]
q_1, & \theta\le t<1.
\end{cases} \quad \text{and}\quad
x(t)=h_1(\mathbb{P}(Y^*>t))=
\begin{cases}
x_2, & 0\le t<\theta,\\[1mm]
x_1, & \theta\le t<1.
\end{cases}
\end{align*}
Hence, 
\begin{align*}
    \rho_{h_1}(Y^*) &=\int_0^1 x(t)\,\d t=\theta x_2+(1-\theta)x_1=\lambda \\ \text{and}\ 
    \rho_{h_1}(X-Y^*)&= \int_0^1 \psi(x(t))\,\d t= \theta\psi(x_2)+(1-\theta)\psi(x_1)
=\delta(\lambda),
\end{align*}
which implies that $\phi(\lambda)\leq\delta(\lambda)$.
Therefore, we conclude that $\phi=\delta$.
\end{proof}

Theorem~\ref{thm:bernoulli} shows that the convexity
of $\phi$ in the Bernoulli setting is driven by the
structure of the aggregate loss rather than the shape
of the distortion functions. Since the loss amount is
fixed whenever a loss occurs, indicator allocations
differ only in the events on which each agent bears
the loss. By choosing these events to be nested, the
corresponding allocations are comonotonic for each agent.
Consequently, by comonotonic additivity of distortion
risk measures, convex combinations of these allocations
generate the corresponding convex combinations of their
risk pairs, regardless of the agents' risk attitudes.
Allowing partial loss sharing thus convexifies the risk
pairs generated by indicator allocations, whose lower
convex envelope characterizes $\phi$.

While Theorem~\ref{thm:bernoulli} characterizes $\phi$ as the lower frontier of
the achievable region in the Bernoulli setting, the same reduction also describes the upper frontier. Define
\begin{align}\label{eq:phi_sup}
\hat \phi(\lambda)
=\sup\left\{
\rho_{h_2}(X-Y):
0\leq Y\leq X,\ 
\rho_{h_1}(Y)=\lambda
\right\},\  \lambda\in [0,\rho_{h_1}(X)].
\end{align}
Under the dual utility interpretation of
\cite{yaari1987dual}, $\hat\phi$ can also be viewed
as the utility frontier. 

\begin{corollary}\label{coro:ber}
Under the assumptions of Theorem~\ref{thm:bernoulli},
we have $\hat\phi(\lambda)=\hat\delta(\lambda)$ for
every $\lambda\in[0,h_1(p)]$, where $\hat\delta$ is
the concave envelope of the function $\psi$ defined
in \eqref{eq:function}.
Moreover, the supremum defining $\hat\phi(\lambda)$
is attained by an allocation of the form
\eqref{eq:allocation_ber}.
The risk possibility set is given by
\begin{align*}
\mathrm{RPS}(X)
=
\operatorname{conv}
\left\{
(h_1(q),h_2(p-q)):q\in[0,p]
\right\}.
\end{align*}
In particular, $\mathrm{RPS}(X)$ is convex.
\end{corollary}

\begin{proof}
The characterization of $\hat\phi$ and the attainment
of its supremum follow from the proof of
Theorem~\ref{thm:bernoulli} by replacing the convex
envelope $\delta$ with the concave envelope $\hat\delta$
and reversing the inequalities.
To characterize $\mathrm{RPS}(X)$, recall from the
proof of Theorem~\ref{thm:bernoulli} that, for any
$0\leq Y\leq X$,
\begin{align*}
\left(\rho_{h_1}(Y),\rho_{h_2}(X-Y)\right)
=
\int_0^1
\left(h_1(q(t)),h_2(p-q(t))\right)\,\d t,
\end{align*}
where $q(t)=\p(Y>t)\in[0,p]$.
Since the convex hull of the curve
$\{(h_1(q),h_2(p-q)):q\in[0,p]\}$ is compact,
we obtain
\begin{align*}
\mathrm{RPS}(X)
\subseteq
\operatorname{conv}
\left\{
(h_1(q),h_2(p-q)):q\in[0,p]
\right\}.
\end{align*}
Conversely, consider any convex combination $\sum_{i=1}^m a_i(h_1(q_i),h_2(p-q_i))$,
where $a_i\geq0$, $\sum_{i=1}^m a_i=1$, and,
without loss of generality, $0\leq q_1\leq\cdots
\leq q_m\leq p$.
By atomlessness, there exist nested events
$B_1\subseteq\cdots\subseteq B_m\subseteq A$
such that $\p(B_i)=q_i$ for each $i\in[m]$.
Let $Y=\sum_{i=1}^m a_i\id_{B_i}$.
By comonotonic additivity, we have
\begin{align*}
\rho_{h_1}(Y)
=\sum_{i=1}^m a_i h_1(q_i),\ \text{and}\ 
\rho_{h_2}(X-Y)
=\sum_{i=1}^m a_i h_2(p-q_i).
\end{align*}
Thus, every point in the convex hull is attainable,
which completes the proof.
\end{proof}

Corollary~\ref{coro:ber} shows that the convexity
in the Bernoulli setting extends to the entire
risk possibility set. This contrasts with
Example~\ref{ex:nonconvex-var-region}, where the
lower boundary is convex but the risk possibility
set itself is not. Moreover, the entire attainable
region can be recovered solely from the risk pairs
generated by indicator allocations.

Since the risk possibility set is convex, every
Pareto-optimal allocation is $\mathbf w$-optimal
for some $\mathbf w\in\Delta_2$. Thus, each
Pareto-optimal allocation minimizes
\begin{align*}
\alpha\rho_{h_1}(Y)
+(1-\alpha)\rho_{h_2}(X-Y),
\qquad 0\leq Y\leq X,
\end{align*}
for some $\alpha\in[0,1]$.
Recall that the inf-convolution of two functions
$h_1,h_2:[0,1]\to\mathbb R$ is defined by
\begin{align*}
(h_1\square h_2)(p)
=
\inf_{q\in[0,p]}
\{h_1(q)+h_2(p-q)\},
\qquad p\in[0,1].
\end{align*}
The following corollary expresses the weighted
inf-convolution of the distortion risk measures
in terms of the inf-convolution of their distortion functions.

\begin{corollary}\label{cor:bernoulli-inf-conv}
Under the assumptions of Theorem~\ref{thm:bernoulli}, for every 
$\alpha \in [0, 1]$,
\begin{align}\label{eq:inf-conv}
(\alpha\,\rho_{h_1} \,\square\, (1 - \alpha)\,\rho_{h_2})(\id_A) 
= (\alpha\,h_1 \,\square\, (1 - \alpha)\,h_2)(p).
\end{align}
\end{corollary}

\begin{proof}
By definition of the inf-convolution and the constraint $0 \le Y \le \id_A$,
\begin{align*}
(\alpha\,\rho_{h_1} \,\square\, (1 - \alpha)\,\rho_{h_2})(\id_A) 
&= \inf_{0 \le Y \le \id_A} \bigl\{ \alpha\,\rho_{h_1}(Y) + (1 - \alpha)\,\rho_{h_2}(\id_A - Y) \bigr\} \\
&= \inf_{\lambda \in [0, h_1(p)]} \bigl\{ \alpha \lambda + (1 - \alpha)\,\phi(\lambda) \bigr\}.
\end{align*}
By Theorem~\ref{thm:bernoulli}, $\phi = \delta$ on 
$[0, h_1(p)]$. It is straightforward to show that
\begin{align*}
\inf_{\lambda \in [0, h_1(p)]} \bigl\{ \alpha \lambda + (1 - \alpha)\, \delta(\lambda) \bigr\}
= \inf_{\lambda \in [0, h_1(p)]} \bigl\{ \alpha \lambda + (1 - \alpha)\,\psi(\lambda) \bigr\}.
\end{align*}
Substituting $q = h_1^{-1}(\lambda) \in [0, p]$ and $\psi(\lambda) = h_2(p - q)$,
\begin{align*}
\inf_{\lambda \in [0, h_1(p)]} \bigl\{ \alpha \lambda + (1 - \alpha)\,\psi(\lambda) \bigr\}
= \inf_{q \in [0, p]} \bigl\{ \alpha\,h_1(q) + (1 - \alpha)\,h_2(p - q) \bigr\}
= (\alpha\,h_1 \,\square\, (1 - \alpha)\,h_2)(p). 
\end{align*}
This completes the proof.
\end{proof}

Theorem~\ref{thm:bernoulli} and
Corollary~\ref{cor:bernoulli-inf-conv} characterize the
lower boundary of the risk possibility set from two
complementary perspectives. The former identifies each
boundary point $(\lambda,\phi(\lambda))$ through a
prescribed risk assessment $\lambda$, whereas the latter
characterizes the supporting lines through weighted-sum
optimization. For each $\alpha\in[0,1)$, the corresponding
supporting line has slope $-\alpha/(1-\alpha)$, with the
minimum weighted sum given by
$(\alpha h_1\square(1-\alpha)h_2)(p)$.
Since $\phi$ is convex, every point on its graph can
be recovered through weighted-sum optimization for
some $\alpha\in[0,1]$.

An additional insight concerns the structure of optimal allocations. While an indicator allocation is sufficient to minimize a weighted sum of the two risk assessments,
attaining a prescribed risk assessment $\lambda$ may
require the agents to share the loss in some outcomes.
Theorem~\ref{thm:bernoulli} shows that at most three
payment levels, $\{0,\theta,1\}$, are sufficient.
In other words, the event $A$ can be partitioned into
regions where the first agent bears none, part or all
of the Bernoulli loss.
This motivates the following finite-dimensional
optimization problem:
\begin{align}\label{eq:phi_three}
\xi(\lambda)=\inf\left\{
\rho_{h_2}(X-Y):
\begin{array}{l}
0\leq Y\leq X,\;
\rho_{h_1}(Y)=\lambda,
Y\text{ takes at most three values}
\end{array}
\right\}.
\end{align}
By Theorem~\ref{thm:bernoulli}, we have
$\xi(\lambda)=\phi(\lambda)$ for every
$\lambda\in[0,h_1(p)]$.
The following example illustrates these results
numerically and examines how the payment levels
and their corresponding probabilities vary along
the lower boundary.

\begin{example}\label{ex:bernoulli}
Let $T(p) = \exp\bigl\{-(-\ln p)^{\gamma}\bigr\}$, $\gamma > 0$, denote the Prelec probability weighting function~\cite{prelec1998probability}, which is inverse S-shaped for $\gamma \in (0, 1)$, linear for $\gamma = 1$ and S-shaped for $\gamma > 1$. 
We consider the Bernoulli aggregate risk $X = \id_A$ with $p = \mathbb{P}(A) = 0.35$, and take $h_1, h_2$ to be Prelec distortion functions with parameters $\gamma_1 = 1.8$ and $\gamma_2 = 0.7$.
\begin{figure}[ht]
\centering
\includegraphics[width=0.75\textwidth]{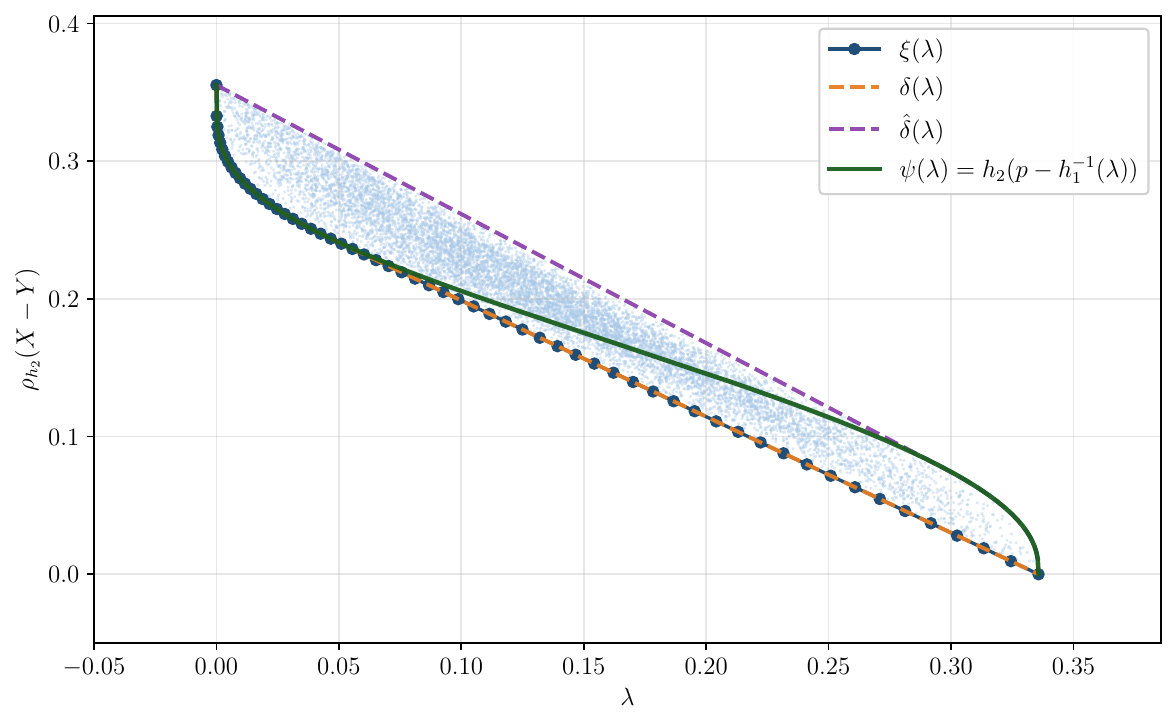}
\caption{Achievable region (blue cloud), the explicit function $\psi$ (green), its convex envelope $\delta$ (orange dashed) and concave envelope $\hat\delta$ (purple dashed), and the numerical curve $\xi$ (blue) for the Bernoulli risk $X = \id_A$ under the Prelec example with $\gamma_1 = 1.8$ and $\gamma_2 = 0.7$.}
\label{fig:phi_ber}
\end{figure}    
Figure~\ref{fig:phi_ber} illustrates Theorem~\ref{thm:bernoulli} and Corollary \ref{coro:ber}. 
It displays the function $\psi$ and its convex and
concave envelopes, $\delta$ and $\hat\delta$, which
characterize the lower and upper boundaries of the
risk possibility set, respectively. The figure also
shows attainable risk pairs
$(\rho_{h_1}(Y),\rho_{h_2}(X-Y))$ obtained by randomly
sampling feasible allocations satisfying $0\leq Y\leq X$.
The numerical curve $\xi$, obtained by restricting
the optimization problem in \eqref{eq:phi_three} to
allocations with at most three payment levels, agrees
with the convex envelope $\delta$, as predicted by
Theorem~\ref{thm:bernoulli}.
\begin{figure}[ht]
\centering
\includegraphics[width=0.8\textwidth]{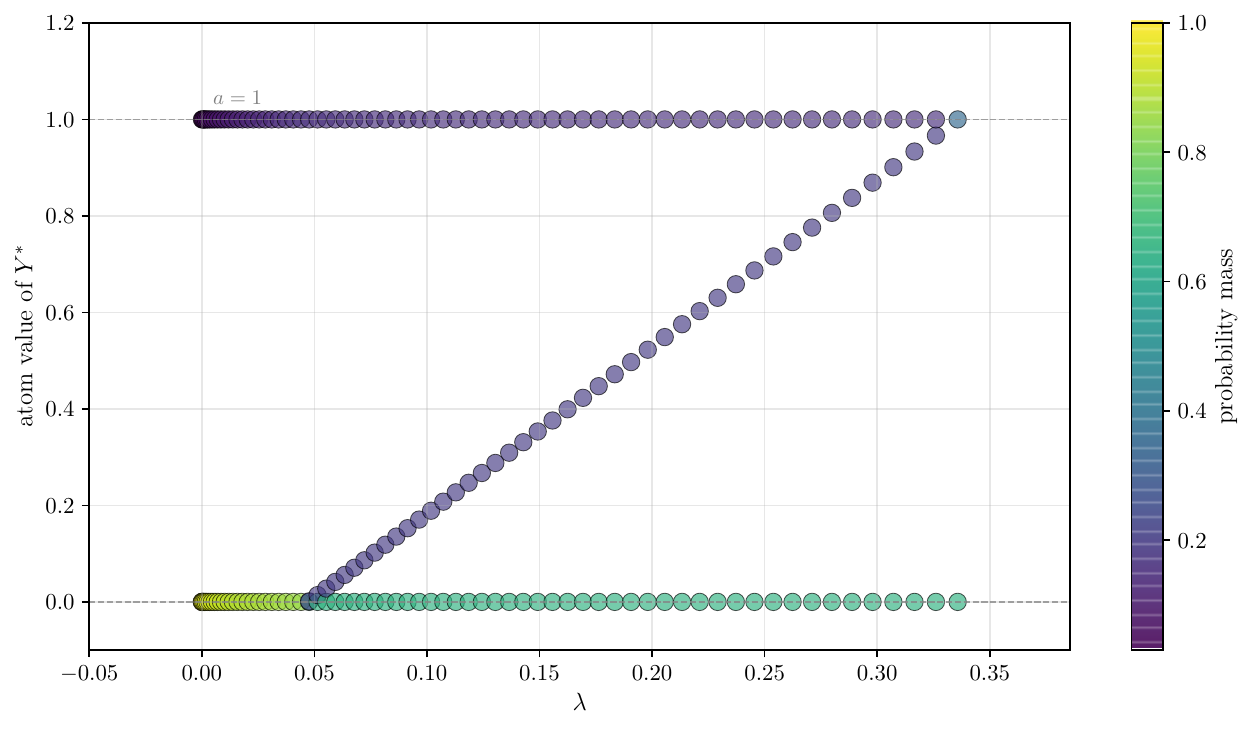}
\caption{Three-atom structure of the optimizer $Y^*_\lambda$ for the Bernoulli risk $X=\id_A$. Color indicates the
probability mass assigned to each atom.}
\label{fig:atoms_ber}
\end{figure} 
Figure~\ref{fig:atoms_ber} illustrates the structure of
the optimal allocations along the frontier. For each
$\lambda$, an optimal allocation takes at most three
values. As $\lambda$ increases, the intermediate payment level gradually rises from $0$ toward $1$, reflecting a progressive transfer of the Bernoulli loss to Agent~1.
\end{example}

The preceding results establish the convexity of $\phi$
for Bernoulli aggregate risks, regardless of the shape
of the distortion functions under the stated assumptions.
A natural question is whether this property extends to
more general loss distributions. The following example shows that even adding a deterministic component to a
Bernoulli loss can destroy the convexity of $\phi$,
despite both agents having identical, smooth and
strictly increasing distortion functions.

\begin{example}
Let $X=1+\id_A$, where $\mathbb P(A)=1/2$, and suppose
that both agents use the distortion function
\[
h(p)=2p^3-2p^2+p
=\frac p2+2p\left(p-\frac12\right)^2.
\]
Since $h(0)=0$, $h(1)=1$, and
$h'(p)=6p^2-4p+1\geq1/3$, this is a strictly
increasing distortion function. Define
\[
\phi(\lambda)
=
\inf\left\{
\rho_h(X-Y):
0\leq Y\leq X,\ \rho_h(Y)=\lambda
\right\}.
\]
Take $\lambda_1=1/4$ and $\lambda_2=1/2$.
To establish the nonconvexity of $\phi$, we show that
\[
\phi\left(\frac{\lambda_1+\lambda_2}{2}\right)
>
\frac{\phi(\lambda_1)+\phi(\lambda_2)}{2},\  i.e.,\  \phi\left(\frac38\right)>\frac{\phi\left(\frac14\right)+\phi\left(\frac12\right)}{2}.
\]
and hence that $\phi$ is not convex.
Since $h(p)\geq p/2$, every nonnegative bounded
random variable $Z$ satisfies
\[
\rho_h(Z)
=
\int_0^\infty h\bigl(\mathbb P(Z>t)\bigr)\,dt
\geq
\frac12\int_0^\infty \mathbb P(Z>t)\,dt
=
\frac12\mathbb E[Z].
\]
Consequently, every feasible allocation $(Y,X-Y)$
satisfies
\begin{equation}\label{ineq:bound_sum}
\rho_h(Y)+\rho_h(X-Y)
\geq \frac12\mathbb E[X]
=\frac34.
\end{equation}
Thus, $\phi(\lambda_i)\geq3/4-\lambda_i$, $i=1,2$.
These bounds can be attained by
$Y_1=\id_{A^c}$ and $Y_2=2\id_A$, respectively.
Indeed, since $h(1/2)=1/4$,
\[
\begin{aligned}
\bigl(\rho_h(Y_1),\rho_h(X-Y_1)\bigr)
&=\left(\frac14,\frac12\right)
=(\lambda_1,\lambda_2),\\
\bigl(\rho_h(Y_2),\rho_h(X-Y_2)\bigr)
&=\left(\frac12,\frac14\right)
=(\lambda_2,\lambda_1).
\end{aligned}
\]
Therefore, $\phi(1/4)=1/2$ and $\phi(1/2)=1/4$.
By \eqref{ineq:bound_sum}, $\phi(3/8)\geq3/8$.
We next show that this inequality is strict.
Suppose, for a contradiction, that $\phi(3/8)=3/8$.
Since the infimum is attained, let $Y^*$ be a
minimizing allocation. Then $\rho_h(Y^*)=\rho_h(X-Y^*)=3/8$.
Also, we have
\begin{equation}\label{eq:individual_equalities}
\rho_h(Y^*)=\frac12\mathbb E[Y^*],
\qquad
\rho_h(X-Y^*)=\frac12\mathbb E[X-Y^*].
\end{equation}
For any nonnegative bounded random variable $Z$,
\[
\rho_h(Z)-\frac12\mathbb E[Z]
=
2\int_0^\infty
S_Z(t)\left(S_Z(t)-\frac12\right)^2\,dt,
\qquad\ \text{where}\
S_Z(t)=\mathbb P(Z>t).
\]
Thus, the above equality becomes zero if and only if
$S_Z(t)\in\{0,1/2\}$ for almost every $t>0$.
By monotonicity and right-continuity of $S_Z$,
this is equivalent to $Z=0$ or $Z=c\id_B$ for some $c>0$, with $\mathbb P(B)=1/2$.
Applying this to
\eqref{eq:individual_equalities}, there exists $c, d>0$ such that
\[
Y^*=c\,\id_B
\ \text{and}\ 
X-Y^*=d\,\id_C,
\qquad\ \text{with}\
\mathbb P(B)=\mathbb P(C)=\frac12.
\]
Moreover, $3/8=\rho_h(Y^*)=c\,h(1/2)= c/4$,
so $c=3/2$, and similarly $d=3/2$. Hence,
$X=Y^*+(X-Y^*)
=3/2(\id_B+\id_C)$,
which takes values only in $\{0,3/2,3\}$.
This contradicts $X\in\{1,2\}$.
Therefore, $\phi(3/8)>3/8$, and hence
\[
\phi\left(\frac{\lambda_1+\lambda_2}{2}\right)
=
\phi\left(\frac38\right)
>
\frac38
=
\frac{\phi(\lambda_1)+\phi(\lambda_2)}{2}.
\]
Thus, $\phi$ is not convex. 
\end{example}

The example also illustrates the economic insight of
Proposition~\ref{prop:homogeneous-equality}.
By \eqref{ineq:bound_sum} and the allocations constructed
above, the minimum aggregate risk assessment is $\inf_{0\leq Y\leq X}
\left\{\rho_h(Y)+\rho_h(X-Y)\right\}=3/4$.
This minimum is attained by assigning the loss of size
$1$ to one agent and the loss of size $2$ to the other.
However, since $\phi(3/8)>3/8$, the lowest common risk assessment satisfies $\lambda^*>3/8$.
Consequently, imposing equality of individual risk
assessments increases the minimum aggregate risk
assessment from $3/4$ to $2\lambda^*>3/4$.
Thus, even when the agents have identical risk
preferences, aggregate efficiency may require unequal
individual risk assessments.


\section{Conclusion}\label{sec:conclusion}

The geometry of constrained risk sharing depends on
both the agents' risk preferences and the feasibility
constraints imposed on their allocations.
Although the classical weighted-sum characterization
of Pareto optimality may fail beyond universal risk
aversion, we show that it remains applicable to
risk-seeking agents when the feasibility constraints
accommodate probabilistic mixing.

For two agents, we develop an alternative approach to
Pareto optimality through a family of constrained
optimization problems. This formulation also provides
insight into the economic implications of convexity.
When two agents have identical risk preferences,
one might expect that equal individual risk assessments
are compatible with minimizing their sum.
We show that this is indeed the case when the frontier
is convex. Without convexity, however, minimizing the
aggregate risk assessment may require one agent to
bear a higher risk assessment than the other.
Thus, identical risk preferences alone do not guarantee the compatibility of equality and aggregate efficiency.

Our analysis of Value-at-Risk and Bernoulli aggregate
risks shows that convexity may arise independently of
the convexity or concavity of the underlying distortion
functions. In the VaR setting, the lower boundary of
the risk possibility set is convex, although the set
itself need not be convex. In the Bernoulli setting,
convexity extends to the entire risk possibility set,
which admits an explicit characterization through
convex and concave envelopes. However, even a
simple modification of the aggregate loss distribution,
such as adding a deterministic component to a Bernoulli
loss, can destroy the convexity of the frontier.
These results highlight the importance of considering
risk preferences and the aggregate loss distribution
jointly when studying constrained Pareto optimality.

\appendix

\section{Proof of Example~\ref{ex:nonconvex-var-region}}
\label{app:nonconvex-var-region}

\begin{proof}
Since $\VaR_{0.3}(X)=2$ and
$\VaR_{0.6}(X)=1$, Corollary~\ref{cor:var_var}
gives
$$
L(\lambda)
=
(\VaR_{0.6}(X)-\lambda)_+
=
(1-\lambda)_+,
\qquad 0\leq\lambda\leq2.
$$
We next determine $U(\lambda)$.
For $0\leq\lambda\leq1$, monotonicity gives
$U(\lambda)\leq\VaR_{0.3}(X)=2$.
Taking $Y=\lambda\id_{A^c}$ yields
$\VaR_{0.3}(Y)=\lambda$ and
$\VaR_{0.3}(X-Y)=2$.
Hence $U(\lambda)=2$.

Now suppose $1<\lambda\leq2$.
We claim that $U(\lambda)\leq1$.
Otherwise, there exists an allocation $Y$
with $\VaR_{0.3}(Y)=\lambda>1$ and $\VaR_{0.3}(X-Y)>1$.
Under the adopted quantile convention, we have
$$
\mathbb P(Y\geq\lambda)\geq0.3,
\qquad
\mathbb P(X-Y\geq\VaR_{0.3}(X-Y))
\geq0.3.
$$
Both events are contained in $A$, since
$X=1$ on $A^c$.
They are disjoint because
$Y+(X-Y)=X\leq2$, whereas the sum
of the two VaR levels exceeds $2$.
Consequently, $1/2=\mathbb P(A)
\geq0.3+0.3=0.6$,
a contradiction.
Thus $U(\lambda)\leq1$.
Conversely, taking $Y=\lambda\id_A$
gives $\VaR_{0.3}(Y)=\lambda$ and $\VaR_{0.3}(X-Y)=1$,
so $U(\lambda)=1$.
This proves \eqref{eq:nonconvex-var-bounds}.

It remains to show that every point
between the lower and upper bounds
is attainable.
By atomlessness, choose $B\subseteq A$
with $\mathbb P(B)=0.3$.
First, let $0\leq\lambda\leq1$ and
$1-\lambda\leq\mu\leq2-\lambda$.
Define $Y=(2-\mu)\id_B+\lambda\id_{B^c}$.
Since $2-\mu\in[\lambda,1+\lambda]$
and $B\subseteq A$, we have
$0\leq Y\leq X$.
Moreover, $\mathbb P(B)=0.3$ and
$\mathbb P(B^c)=0.7$ imply $\VaR_{0.3}(Y)=\lambda$.
The residual loss is
$$
X-Y
=
\mu\id_B
+(2-\lambda)\id_{A\setminus B}
+(1-\lambda)\id_{A^c}.
$$
Since
$1-\lambda\leq\mu\leq2-\lambda$,
and the three events have probabilities
$0.3$, $0.2$, and $0.5$, respectively,
we obtain
$\VaR_{0.3}(X-Y)=\mu$.

Next, let $0\leq\lambda\leq1$ and
$2-\lambda\leq\mu\leq2$.
Taking $Y=(2-\mu)\id_A+\lambda\id_{A^c}$
gives $X-Y=\mu\id_A+(1-\lambda)\id_{A^c}$.
Since $0\leq2-\mu\leq\lambda$
and $\mu\geq1-\lambda$,
we have $\VaR_{0.3}(Y)=\lambda$ and $\VaR_{0.3}(X-Y)=\mu$.

Finally, let $1<\lambda\leq2$ and
$0\leq\mu\leq1$.
Define $Y
=
2\id_B
+\lambda\id_{A\setminus B}
+(1-\mu)\id_{A^c}$.
Then $0\leq Y\leq X$ and
$X-Y
=
(2-\lambda)\id_{A\setminus B}
+\mu\id_{A^c}$.
Using
$\mathbb P(B)=0.3$,
$\mathbb P(A\setminus B)=0.2$,
and $\mathbb P(A^c)=0.5$,
we obtain $\VaR_{0.3}(Y)=\lambda$ and $\VaR_{0.3}(X-Y)=\mu$.

Thus every $(\lambda,\mu)$ satisfying
$0\leq\lambda\leq2$ and
$L(\lambda)\leq\mu\leq U(\lambda)$
is attainable.
Combining this with the bounds already
established yields
\eqref{eq:nonconvex-var-region}.
\end{proof}

\bibliographystyle{apalike}
\bibliography{ref}

\end{document}